\documentclass[journal,10pt]{IEEEtran}

\usepackage{amsmath,amssymb,amsfonts,amsthm}
\usepackage{mathtools}
\usepackage{bbm}
\usepackage{algorithm}
\usepackage{algpseudocode}
\usepackage{xcolor}

\newtheorem{lemma}{Lemma}
\newtheorem{theorem}{Theorem}

\usepackage[colorlinks,linkcolor=blue,anchorcolor=blue,citecolor=blue,urlcolor=black]{hyperref}

\title{Prediction-Powered Adaptive Evaluation of AI-based Wireless Systems}
\author{ Jiechen Chen, \IEEEmembership{Member,~IEEE}, Tamerlan Aghayev, Salvatore D’Oro, \IEEEmembership{Senior Member,~IEEE}, Michele Polese,  \IEEEmembership{Member,~IEEE}, and Osvaldo Simeone,~\IEEEmembership{Fellow,~IEEE}
\thanks{J. Chen is with the Department of Engineering, King’s College London, London, WC2R 2LS, UK (email: jiechen.chen@kcl.ac.uk).  T. Aghayev, S. D’Oro and M. Polese are with the Institute for Intelligent Networked Systems, Northeastern University, Boston, MA 02115 USA (email: aghayev.t@northeastern.edu; s.doro@northeastern.edu; m.polese@northeastern.edu). O. Simeone is with the Institute for Intelligent Networked Systems,
Northeastern University London, One Portsoken Street, London, E1 8PH,
UK (email: o.simeone@nulondon.ac.uk). \\
This work was supported by the European Research Council (ERC) under the European Union’s Horizon Europe Programme (grant agreement No. 101198347), by an Open Fellowship of the EPSRC (EP/W024101/1), by the EPSRC project (EP/X011852/1), and by the U.S. NSF under grant TI-2449452. Views and opinions expressed are however those of the author(s) only and do not necessarily reflect those of the European Union or the European Research Council. Neither the European Union nor the granting authority can be held responsible for them.
 }
\vspace*{-0.8cm}
}

\begin{document}

\maketitle

\begin{abstract}
Benchmarks for AI-based wireless functions ideally combine a large test dataset, or alternatively a simulation or emulation platform, with a library of historical models that were designed and evaluated by others. Evaluating a new candidate model on such a benchmark can be costly, since each test sample may require a ray-tracing simulation, a real-time network emulation, or a slot on shared hardware-in-the-loop infrastructure. This paper addresses the problem of estimating the performance of a candidate model on a fixed benchmark with statistically valid guarantees, while evaluating the model on as few test instances as possible. To this end, we introduce  adaptive prediction-powered evaluation (aPPE). aPPE uses a factor model fitted on the outcomes of the historical models to predict the outcomes of the candidate model, selects the test samples adaptively, and corrects the predictions via inverse-probability weighting. A mixture of betting-based e-processes over several levels of reliance on the predictions yields a confidence sequence that contains the benchmark performance at all evaluation rounds with a prescribed probability. Therefore, the evaluator can stop as soon as the current confidence interval is sufficiently narrow, and the guarantee holds in finite samples and for any accuracy of the predictions, which affect only sample efficiency. Experiments on modulation classification with the RadioML~2018.01A dataset, on sensing-aided beam prediction with the DeepSense~6G dataset, on MIMO-OFDM channel estimation with Sionna Bench, and on AI-aided link adaptation in a real-time OpenAirInterface-based network emulator show that aPPE maintains the nominal coverage under data-dependent stopping, whereas fixed-budget prediction powered evaluation does not, and that aPPE reduces the emulation time by 75\% to 90\% as compared to full validation.
\end{abstract}
 

\section{Introduction}
\label{intro}
 
\subsection{Context}
\label{subsec:context}
 
AI-based functions are under study for almost every layer of the wireless protocol stack, including channel state information (CSI) compression~\cite{wen2018deep}, beam selection~\cite{ali2017millimeter},
modulation classification~\cite{oshea2018}, link adaptation~\cite{aghayev2026improving}, scheduling~\cite{polese2022colo}, and network slicing~\cite{tsampazi2024pandora}. Replicating the same experiments  is generally hard due to different hardware platforms, closed-source code and non-public or diverse datasets, which results in performance claims being still largely self-reported and hard to validate and compare. Comparable and reproducible claims instead require common benchmarks, i.e., a measuring instrument that is fixed and agreed upon before evaluation. For example, in the 3GPP Release-19 study on AI/ML-based CSI compression, ten independent sources evaluated learned encoders against the same Release-16 eType-II codebook baseline, and reported gains in reconstruction accuracy for the strongest spatial stream that range from $1.4\%$ to $21.4\%$~\cite{shafi2025industrial}.
 
Benchmarks for wireless AI take several forms. The simplest form is a dataset of measured or synthetic samples, such as the RadioML~2018.01A dataset for modulation classification~\cite{oshea2018} or the DeepSense~6G dataset for sensing-aided beam prediction~\cite{deepsense6g}. When the success criterion depends on the propagation environment, samples can be generated by site-specific ray tracing~\cite{alkhateeb2019deepmimo, hoydis2023sionnart}, and, when performance is defined at the link or protocol-stack level, each sample can require a full simulation or emulation run. Hybrid platforms combine emulated channels with real radios and protocol stacks in the loop, as in the Colosseum emulator~\cite{bonati2021colosseum}, which supports open-source frameworks for the development and test of RAN intelligent controller applications~\cite{openrangym} and network digital twins~\cite{bonati2024twinning}. 

Standardization and industry consortia are also moving in this direction. For example, in Release~20, 3GPP specifies a test decoder for the evaluation of CSI encoders, and examines a standardized dataset format with dataset exchange between vendors~\cite{lin2025tale}. Moreover, community challenges score submissions on a fixed dataset with a fixed success criterion~\cite{rosa2022bacalhaunet}.
 
As discussed in~\cite{marti2026sionna}, benchmarks typically include: (\emph{i}) a performance measure;  (\emph{ii}) a large dataset, or a simulation or emulation platform, for evaluation; and (\emph{iii}) a collection of existing models and solutions already scored for comparison. Since the benchmark can include large datasets and test cases,  evaluating a new candidate model on the complete benchmark can be expensive. Each test sample may require a model execution in a ray-tracing simulator, in a real-time emulator, and even over the air, which can be expensive and time consuming as the candidate needs to be evaluated against the entire test set, benchmark scenarios and hardware platforms. 

 \begin{figure*}[t!]
    \centering
    \includegraphics[width=1.0\linewidth]{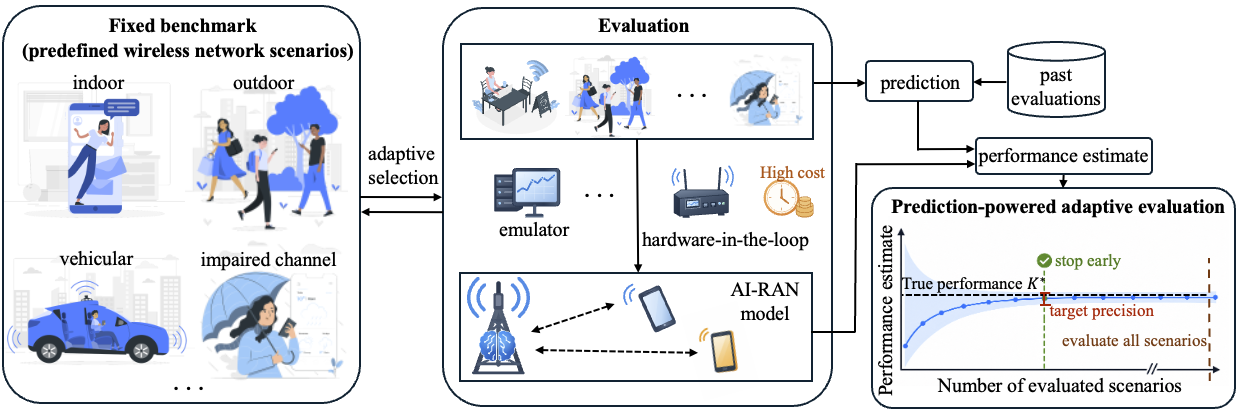}
    \caption{Prediction-powered adaptive evaluation of an AI model on a fixed benchmark of predefined wireless network scenarios. Instead of evaluating the model on every scenario included in the benchmark, the evaluator adaptively chooses the next scenario, with each evaluation generally requiring a costly run on an emulator or a hardware-in-the-loop testbed. The outcomes of the evaluated scenarios, combined with predictions from historical models, yield a confidence interval for the benchmark performance that is valid at every round, so that the evaluation can stop as soon as the interval is sufficiently narrow to meet a given precision requirement.}
    \label{system}
\end{figure*}
 
This paper addresses the problem of obtaining statistically valid estimates of the performance of a candidate AI  model on a subset of a fixed benchmark without the need to actually validate the model against the entire benchmark. In short, our goal is to reduce the cost and scope of testing and validation activities in terms of model executions, data samples, and simulator or emulator runs while retaining testing accuracy and statistical relevance. Statistical validity means that the evaluator reports a confidence interval that contains the true benchmark performance with a prescribed probability. As illustrated in Fig.~\ref{system}, cost control is ensured by allowing the evaluator to test the model on a subset of the benchmark,  stopping as soon as the interval is sufficiently narrow.  These two requirements are in tension, as a conventional confidence interval loses its guarantee if the evaluator monitors it and stops on the basis of the observed outcomes~\cite{johari2022always}. The historical models provide side information that can reduce the cost, but the predictions derived from them can be inaccurate for a new model, and must not compromise the validity of the reported interval.

\subsection{Related Work}
\label{subsec:related}
\emph{Benchmarks for wireless AI:} Prior work on wireless benchmarks focuses on the construction of the measuring instrument, i.e., on datasets~\cite{oshea2018, deepsense6g, alkhateeb2019deepmimo}, simulators~\cite{hoydis2023sionnart}, and emulation platforms~\cite{bonati2021colosseum, openrangym, bonati2024twinning}. Models are then scored on the complete test set, and the cost and the statistical reliability of this score are rarely addressed.
 
\emph{Sample-efficient model evaluation:} In machine learning, several methods reduce the number of labeled test samples that are necessary to evaluate a model. Active testing selects informative test samples with a surrogate model, and removes the resulting selection bias via importance weighting~\cite{kossen2021active,elvira2021multiple, elvira2022optimized}. Benchmark-compression methods use the outcomes of previously evaluated models, e.g., via item response theory, to select a small and representative subset of a large benchmark~\cite{polo2024tinybenchmarks}. These methods produce point estimates, and do not provide confidence intervals with guaranteed coverage. Prediction-powered inference combines the predictions of a model on many samples with true outcomes on a few samples, and yields valid confidence intervals for arbitrary predictors~\cite{angelopoulos2023prediction}. Its tuned version adapts the reliance on the predictions to their quality~\cite{angelopoulos2023ppi++}, and active statistical inference selects the labeled samples adaptively~\cite{zrnic2024active}. Prediction-powered evaluation (PPE)~\cite{wu2026efficient} applies these ideas to the evaluation of a candidate model on a fixed benchmark: a factor model, fitted on the outcomes of historical models, predicts the outcomes of the candidate model, and an adaptive sampling policy selects the test samples. However, PPE fixes the number of evaluations in advance, and its confidence interval relies on a central limit theorem. In practice, this implies that the confidence interval produced by PPE can overestimate the coverage probability. This, in turn, may cause the evaluation procedure to mistakenly accept a confidence interval at an inflated reliability level. 
 
\emph{Anytime-valid inference:} Confidence sequences are sequences of confidence intervals that contain the target quantity simultaneously at all times with a prescribed probability, and hence remain valid under arbitrary data-dependent stopping~\cite{johari2022always, howard2021time}. The testing-by-betting framework~\cite{shafer2021testing} constructs confidence sequences using  statistics whose average is controlled under the given statistical model, known as nonnegative test martingales or more generally e-processes, and yields tight confidence sequences for the mean of bounded random variables~\cite{waudbysmith2024estimating} and for finite populations sampled without replacement~\cite{waudbysmith2020confidence}. Anytime-valid guarantees have also been combined with active sample selection, e.g., for risk control~\cite{xu2024active}, and e-process methods have been developed for adaptive settings~\cite{park2026adaptive}. To the best of our knowledge, no prior method combines predictions from historical models, adaptive sample selection, and finite-sample anytime-valid guarantees for the evaluation of a candidate model on a fixed benchmark.

\subsection{Main Contributions}
\label{subsec:contributions}
 
This paper proposes adaptive prediction-powered evaluation (aPPE), an evaluation method that uses the historical models of a benchmark to reduce the cost of evaluation, while it retains finite-sample and anytime-valid guarantees. The main contributions are as follows:
 
\begin{itemize}
\item \emph{Problem formulation:} We formulate the adaptive evaluation of a candidate wireless AI model on a fixed benchmark of $N$ samples. The target is the success rate on the benchmark itself, so that no probabilistic model of the data is assumed, and all randomness is due to the sample selection of the evaluator. The cost is measured by the number of distinct model executions, and the evaluator can stop at any time as soon as one or more criteria are met, e.g., when the confidence interval is sufficiently narrow.
 
\item \emph{Methodology:} We introduce a tunable prediction-powered estimator, which controls the reliance on the predictions of the factor model and remains unbiased for every reliance level and for every history-dependent sampling policy. Based on this estimator, aPPE builds betting-based e-processes for a grid of reliance levels, and combines them into a single confidence sequence. The mixture removes the need to choose the reliance level in advance, since a high reliance can be beneficial when few outcomes are available, whereas a low reliance protects against inaccurate predictions.
 
\item \emph{Theoretical guarantee:} We prove that the aPPE confidence sequence contains the true benchmark performance at all evaluation rounds with probability at least $1-\delta$, with $\delta\in(0,1)$ being an arbitrarily large controllable parameter. The guarantee holds in finite samples, at any data-dependent stopping time, and for any accuracy of the factor model, which affects only the efficiency of the evaluation.
 
\item \emph{Experimental validation:} We evaluate aPPE on wireless datasets, link-level simulation, and real-time RAN emulation. Specifically, we consider modulation classification with the RadioML 2018.01A dataset \cite{oshea2018}, sensing-aided beam prediction with the DeepSense 6G dataset \cite{deepsense6g}, MIMO-OFDM channel estimation with Sionna Bench \cite{marti2026sionna}, and AI-aided link adaptation in a real-time emulator built on OpenAirInterface \cite{aghayev2026improving}. The results show that PPE provides overconfident intervals, causing the evaluation to stop too early, whereas aPPE produces valid confidence intervals at the stopping time. Moreover, mixture over levels of reliance on the preidctors of the factor model can reduce the number of evaluation rounds.  Thanks to these properties, aPPE is seen to decrease the emulation time  in the OpenAirInterface setting by 75\% to 90\% as compared to full validation.
\end{itemize}
 
The rest of the paper is organized as follows. Sec.~\ref{sec:system_model} describes the system model and formulates the problem. Sec.~\ref{sec:prediction_powered} reviews PPE. Sec.~\ref{sec:anytime_betting} develops aPPE and its guarantee. Secs.~\ref{sec:experiments_rewritten} and~\ref{sec:emulation} present the experiments on wireless datasets and link-level simulation, and on real-time RAN emulation. Sec.~\ref{sec:conclusion} concludes the paper.

\section{System Model and Problem Formulation}
\label{sec:system_model}

In this section, we formulate the problem of adaptive evaluation of a candidate wireless AI model on a given test dataset. Our goal is to reliably estimate the performance of the model on the full dataset, while evaluating it on as few test samples as possible. To enforce reliability, the evaluation process generates a confidence interval for the  true target performance evaluated on entire test dataset, while enforcing the requirement that the interval  includes the target performance with a prescribed probability.

\subsection{Performance Benchmark}
\label{subsec:target_performance}

We consider a model $f$ pre-designed for a wireless communication task, such as scheduling \cite{polese2022colo}, network slicing \cite{tsampazi2024pandora}, modulation classification \cite{oshea2018}, CSI compression \cite{wen2018deep}, or beam selection \cite{ali2017millimeter}. To evaluate this model, we use a fixed benchmark test dataset $\mathcal{D} = \{z_i\}_{i=1}^{N}$ containing $N$ data points $z_i$. The dataset $\mathcal{D}$ is  a standard benchmark for the given task, which may have been selected and agreed upon by relevant consortia or organizations. Each data point $z_i$ in $\mathcal{D}$ may consist of an input-output pair $z_i=(\mathbf{x}_i, y_i)$ \cite{wen2018deep} or of time series reporting system configuration settings, traffic traces, and KPIs \cite{bonati2024twinning}. For example, the RadioML 2018.01A dataset \cite{oshea2018} provides samples including I/Q frames $\mathbf{x}_i$ and labels $y_i$ reporting  ground-truth modulation classes. In contrast, each sample $z_i$ in the Open RAN traffic twinning dataset \cite{bonati2024twinning} is a trace of slicing and scheduling configurations, traffic, and KPIs, with no label $y_i$. The dataset is considered to be fixed and no underlying probabilistic population model is assumed to have generated its samples.

For each test data point  $z_i$, we define a binary success indicator $k_i\in\{0,1\}$ that records whether the model, when applied to $z_i$, satisfies a task-specific success criterion. In a supervised setting with data pair $z_i=(\mathbf{x}_i, y_i)$, the model's output $f(\mathbf{x}_i)$ is successful when it is close, according to a suitable metric, to the true label $y_i$. In other settings, evaluating the success indicator $k_i$ may require the deployment of model $f$ within a simulator complying with the conditions described by data $z_i$. For instance, for a scheduling algorithm $f$, the indicator $k_i$ may record whether some requirements in terms of latency and throughput are satisfied \cite{nahum2025intent}.

We define the target performance of the candidate model as its average
success rate over the complete test dataset, i.e.,
\begin{equation}
K^*=\frac{1}{N} \sum_{i=1}^{N}k_i.
\label{eq:target_performance}
\end{equation}
The key difference between the empirical  performance metric $K^*$ in \eqref{eq:target_performance} and the conventional expected success rate evaluated with respect to a hypothetical underlying population distribution is that the measure $K^*$ is a deterministic property of the given benchmark dataset $\mathcal{D}$, thus not relying on any probabilistic assumption. Accordingly, the guarantees derived in this paper concern the performance on the agreed benchmark $\mathcal{D}$, and any randomness arises solely from the evaluator's sampling of test indices within the dataset $\mathcal{D}$.

\subsection{Adaptive Evaluation Problem}
\label{subsec:adaptive_problem}

Computing the average success rate $K^*$ requires evaluating the candidate model $f$ on all $N$ test samples in dataset $\mathcal{D}$. This may be costly when each evaluation involves high-fidelity simulations or on-hardware execution. For instance, evaluating an AI-based radio resource management function may require running the candidate model as an xApp on a RAN Intelligent Controller (RIC) driven by an emulated network within a hardware-in-the-loop infrastructure \cite{bonati2021colosseum,openrangym}.
In order to enhance the efficiency of model evaluation, our goal is to produce a confidence interval with a user-defined width and coverage probability for  the performance $K^*$, while testing the model on only a subset of the test samples in dataset $\mathcal{D}$.

To this end, at evaluation round $t$, the evaluator draws an index $I_t\in\{1, \ldots, N\}$ according to a distribution $\mathbf{q}_t=[q_{t,1},\ldots,q_{t,N}]$. The sampling distribution may depend on the history $\mathcal{H}_t=(I_1,k_{I_1},\ldots, I_{t-1}, k_{I_{t-1}})$ of indices and outcomes observed before round $t$, allowing test samples to be selected adaptively. After the index $I_t$ is selected, the candidate model $f$ is applied to data $z_{I_t}$ to obtain the success indicator $k_{I_t}$. Note that, in order to facilitate statistical analysis,  we allow for sampling with replacement, and, if the same sample was evaluated previously, its stored outcome can be reused without another model execution. Sampling with replacement is also adopted in PPE~\cite{wu2026efficient}, where ad hoc variants without replacement are demonstrated to be generally unreliable (see \cite[Appendix B]{wu2026efficient}).

Using all the success indicators $k_{I_1}, \ldots, k_{I_t}$ collected so far, the evaluator constructs a confidence interval $\mathcal{C}_t=[L_t,U_t]$, with $0 \leq L_t \leq U_t \leq 1$, for the target performance $K^*$. Evaluation stops once the confidence interval is sufficiently narrow, i.e., if $U_t-L_t \leq W_{\rm th}$ for a given threshold $W_{\rm th} \in [0,1]$, or once the maximum number of evaluation rounds $N$ is reached. Note that the maximum number of evaluation rounds is set to $N$ in order not to exceed the complexity of a standard evaluation or the entire dataset $\mathcal{D}$. Accordingly, the stopping time is expressed as
\begin{equation}
T
=
\inf
\left\{
t\geq1
\;\middle|\;
U_t-L_t
\leq
W_{\mathrm{th}}
\ \text{or}\
t=N
\right\}.
\label{eq:stopping_time}
\end{equation}
Using the stopping time \eqref{eq:stopping_time}, if the desired confidence width is reached early, the candidate model can be evaluated on substantially fewer than all $N$ test samples.

The goal is to guarantee that, for a prescribed error probability $\delta\in(0,1)$, the target performance $K^*$ lies in the confidence interval $\mathcal{C}_T$ at stopping time $T$ in \eqref{eq:stopping_time} with probability no smaller than $1-\delta$, i.e., 
\begin{equation}
\Pr
\left(
K^* \in\mathcal{C}_T
\right)
\geq
1-\delta,
\label{eq:anytime_objective}
\end{equation}
where the probability is taken with respect to the evaluator's sampling of test indices.

\section{Fixed-Sample Evaluation}
\label{sec:prediction_powered}

In this section, we review the prediction-powered evaluation (PPE) framework introduced in reference \cite{wu2026efficient}, in which the number of evaluation rounds $T=\bar{T}$ is fixed a priori and cannot be adapted based on past evaluations as in  \eqref{eq:stopping_time}.

\subsection{Evaluation Predictor}
\label{subsec:factor_model}
PPE relies on a pre-trained factor model to predict the success indicators $k_i$ associated with data points $z_i$ for the given model $f$ being evaluated. The factor model includes vectors $\mathbf{v}_i \in \mathbbm{R}^d$, one for each data point $i=1, \ldots, N$. Given a model $f$, described by an a-priori unknown vector $\mathbf{u} \in \mathbbm{R}^d$, the success indicator $k_i$ is modeled as a Bernoulli random variable with probability
\begin{align}
    p_i = \sigma(\mathbf{u}^{\top} \mathbf{v}_i), \label{factor}
\end{align}
where $\sigma(x)=1/(1+\exp(-x))$ is the sigmoid function. Accordingly, the probability $p_i$ serves as an estimate of score $k_i$. We refer to Appendix~I for a description of the training process of the factor models, which requires the offline evaluation of a number of models on the same benchmark dataset $\mathcal{D}$.

Since the latent vector $\mathbf{u}$ for the model is unknown, PPE relies on a Bayesian online estimate. The prior is set following an empirical Bayesian approach as $\mathbf{u}\sim\mathcal{N}(\boldsymbol{\mu}_0,\boldsymbol{\Sigma}_0)$, where $\boldsymbol{\mu}_0$ and $\boldsymbol{\Sigma}_0$ are the empirical mean and covariance of the historical model factors $\{\hat{\mathbf{u}}_m\}_{m=1}^{M}$ learned when training the factor model (see Appendix~I), i.e.,
\begin{align}
\boldsymbol{\mu}_0 = \frac{1}{M}\sum_{m=1}^{M}\hat{\mathbf{u}}_m, \label{eq:prior_mean}
\end{align}
and
\begin{align}
    \boldsymbol{\Sigma}_0 = \frac{1}{M}\sum_{m=1}^{M}\big(\hat{\mathbf{u}}_m-\boldsymbol{\mu}_0\big)\big(\hat{\mathbf{u}}_m-\boldsymbol{\mu}_0\big)^{\top}. \label{eq:prior_cov}
\end{align}

After test sample $I_t$ is selected and its corresponding outcome $k_{I_t}$ is observed, the posterior distribution of the candidate model factor is updated using the online Laplace approximation~\cite{wu2026efficient}. Starting from the prior parameters $\boldsymbol{\mu}_0$ and $\boldsymbol{\Sigma}_0$, let $p_{t-1,i}=\sigma(\boldsymbol{\mu}_{t-1}^{\top}\mathbf{v}_i)$, $i=1,\ldots,N$, be the current estimate via model \eqref{factor}, and let $w_t=p_{t-1,I_t}(1-p_{t-1,I_t})$ be the corresponding variance. Then, the posterior covariance is updated as
\begin{equation}
\boldsymbol{\Sigma}_t=\boldsymbol{\Sigma}_{t-1}-\frac{w_t\boldsymbol{\Sigma}_{t-1}\mathbf{v}_{I_t}\mathbf{v}_{I_t}^{\top}\boldsymbol{\Sigma}_{t-1}}{1+w_t\mathbf{v}_{I_t}^{\top}\boldsymbol{\Sigma}_{t-1}\mathbf{v}_{I_t}},
\label{eq:post_cov}
\end{equation}
and the posterior mean is updated as
\begin{equation}
\boldsymbol{\mu}_t=\boldsymbol{\mu}_{t-1}+\boldsymbol{\Sigma}_t\,(k_{I_t}-p_{t-1,I_t})\,\mathbf{v}_{I_t}.
\label{eq:post_mean}
\end{equation}

\subsection{Fixed-Sample Prediction-Powered Estimator}

At evaluation round $t$, the factor model \eqref{factor} provides the predicted success probability $p_{t-1,i}$ for every test sample $i$. Averaging these predictions yields an estimate of the average success rate $K^*$, which is, however, generally biased. In PPE, this bias is corrected using the observed outcome at the selected sample, giving the estimate
\begin{equation}
\hat{K}_t = \underbrace{\frac{1}{N}\sum_{i=1}^{N}
p_{t-1,i}}_{\text{prediction baseline}}+
\underbrace{\frac{k_{I_t}-p_{t-1,I_t}}
{Nq_{t,I_t}}}_{\text{inverse-probability
correction}} .
\label{eq:phi_faq}
\end{equation}
Following standard inverse-probability weighting (IPW) \cite{hansen1943theory},  the factor $1/q_{t,I_t}$ in  \eqref{eq:phi_faq} accounts for the fact that different test samples may be selected with different probabilities, and one can directly verify that the estimate is unbiased, i.e., we have $\mathbbm{E}[\hat{K}_t]=K^*$, for any sampling distribution $\mathbf{q}_t$ that is computed from the outcomes $\mathcal{H}_t$ observed before round $t$ and assigns strictly positive probability to every test sample. Indeed, the predictions $\{p_{t-1, i}\}_{i=1}^N$ and $\mathbf{q}_t$ are then fixed when $I_t$ is drawn, and averaging the correction term over $I_t \sim \mathbf{q}_t$ cancels the bias of the prediction baseline (see also Theorem 3.1 in \cite{wu2026efficient}).

Finally, averaging over a fixed number $\bar{T}\le N$ of evaluation rounds yields the estimator
\begin{equation}
\hat{K}=\frac{1}{\bar{T}}\sum_{t=1}^{\bar{T}}\hat{K}_t . \label{est} 
\end{equation}

Under regularity conditions on the sampling policy, a central limit theorem yields the asymptotic confidence interval $\mathcal{C}_{\bar{T}} = [\hat{K} \pm \Phi^{-1}(1-\delta/2)\hat{\sigma}/\sqrt{\bar{T}}]$, where $\Phi^{-1}(\cdot)$ is the inverse cumulative distribution function of the standard Gaussian distribution and $\hat{\sigma}^2$ is a computable plug-in variance estimator \cite{wu2026efficient}. This interval satisfies the asymptotic coverage guarantee
\begin{equation}
\lim_{\bar{T}\to\infty}
\Pr\left(
K^* \in \mathcal{C}_{\bar{T}}
\right)
= 1-\delta,
\label{eq:asymptotic_coverage}
\end{equation}
where the probability is taken with respect to the evaluator's sampling of test indices, and the limit is taken along a sequence of benchmarks whose size $N$ grows with $\bar{T} \leq N$.

\subsection{Adaptive Sample Selection}
\label{subsec:adaptive_sampling}
PPE selects the sampling probability $\mathbf{q}_t$ as 
\begin{equation}
q_{t,i}=\frac{\tau}{N}+
(1-\tau)
\frac{
h_{t,i}
}{
\sum_{k=1}^{N}
h_{t,k}
},
\qquad
i=1,\ldots,N,
\label{eq:sampling}
\end{equation}
where $0 < \tau \leq 1$ is an exploration probability and $h_{t,i}$ is a score assigned to data point $z_i$ that captures: (i) the variance of the performance estimate; and (ii) the novelty of data point $z_i$ as compared to data points selected in previous rounds. Details on the calculation of the score $h_{t,i}$ can be found in Appendix~II. The uniform component in \eqref{eq:sampling} guarantees
\begin{equation}
q_{t,i}\ge\frac{\tau}{N},\quad i=1,\ldots,N,
\label{eq:q_lower}
\end{equation}
so that every test sample is selected with strictly positive probability.

\section{Anytime-Valid Adaptive Evaluation}
\label{sec:anytime_betting}

The PPE framework reviewed in the previous section operates with a fixed budget $\bar{T}$ of evaluations. An evaluator who monitors the interval and stops as soon as it is sufficiently narrow, as in the stopping rule \eqref{eq:stopping_time}, would cause the guarantee to fail due to the bias caused by post-selection \cite{johari2022always}. Moreover, the coverage guarantee \eqref{eq:asymptotic_coverage} provided by the central limit theorem is asymptotic rather than exact as in \eqref{eq:anytime_objective}.

To address these limitations of PPE, in this section, we develop adaptive PPE (aPPE), a novel evaluation strategy that outputs arbitrary data-driven stopping rules as in \eqref{eq:stopping_time}, while ensuring the finite-sample guarantee \eqref{eq:anytime_objective}.

\subsection{Tunable Prediction-Powered Evaluation}
\label{subsec:corrected_observation}

We start by generalizing the PPE evaluation to include a factor $0 \leq \rho \leq 1$ that dictates the reliance of the estimator on the predictions. Similarly to \cite{angelopoulos2023ppi++}, the resulting tunable PPE is given by
\begin{equation}
\hat{K}_{t}(\rho)
=
\underbrace{
\frac{\rho}{N}
\sum_{i=1}^{N}
p_{t-1,i}
}_{\text{prediction baseline}}
+
\underbrace{
\frac{
k_{I_t}
-
\rho p_{t-1,I_t}
}{
Nq_{t,I_t}
}
}_{\text{inverse-probability correction}}.
\label{eq:corrected_observation}
\end{equation}
Setting $\rho=1$ recovers \eqref{eq:phi_faq}, while the choice $\rho=0$ discards the prediction baseline and reduces to the IPW estimator $k_{I_t}/(Nq_{t,I_t})$ \cite{hansen1943theory}. Intermediate values interpolate between the two. The proposed PPE retains the property of unbiasedness. Moreover, by the bound \eqref{eq:q_lower}, the tunable PPE satisfies
\begin{equation}
-\frac{\rho}{\tau}\le\hat{K}_t(\rho)\le\rho+\frac{1}{\tau}.
\label{eq:phi_bound}
\end{equation}

\begin{lemma}[Unbiasedness]
For any sampling distribution $\mathbf{q}_t$ dependent on historical observation $\mathcal{H}_t$, with strictly positive entries, i.e., $q_{t,i}>0$ for all $i=1,\dots,N$, and for any reliance level $0 \leq \rho \leq 1$, we have 
\begin{equation}
\mathbb{E}\left[\hat{K}_{t}(\rho)\right] = K^*,
\label{eq:unbiased}
\end{equation}
where the expectation is taken over the distribution $\mathbf{q}_t$.
\end{lemma}

\begin{proof}
Proof is provided in Appendix~III.
\end{proof}

\subsection{Confidence Sequence}
\label{subsec:betting_processes}

In order to ensure the condition \eqref{eq:anytime_objective}, the proposed aPPE constructs a confidence sequence for the target average success rate $K^*$. A confidence sequence $[L_t, U_t]$ for $t=1, 2, \ldots$ has the anytime validity property $\Pr[K^* \in [L_t, U_t]~ \text{for all} ~t=1,2, \ldots] \geq 1-\delta$, which in turn implies the desired inequality \eqref{eq:anytime_objective} for the stopping time \eqref{eq:stopping_time}. Confidence sequences are obtained by following the e-sequence-based methodology presented in \cite{park2026adaptive}, which is an example of the general testing-by-betting approach \cite{shafer2021testing}.

The confidence sequence $[L_t, U_t]$ takes the form 
\begin{align}
    &~L_t &= \sup\Big\{K_0\in[0,1] : \bar{E}_t^L(K_0) \geq \frac{1}{\epsilon\delta}\Big\}, ~\text{and} \notag \\
    &~U_t &= \inf\Big\{K_0\in[0,1] : \bar{E}_t^U(K_0) \geq \frac{1}{(1-\epsilon)\delta}\Big\}, \label{eq:cs}
\end{align}
with the conventions $\sup\emptyset=0$ and $\inf\emptyset=1$, where $0 < \epsilon < 1$ is a hyperparameter, and $\bar{E}_t^L(K_0)=\max_{0\le r\le t}E_r^L(K_0)$ and $\bar{E}_t^U(K_0)=\max_{0\le r\le t}E_r^U(K_0)$ are their running maxima. Taking running maxima ensures that a candidate value $K_0$, once excluded, is not readmitted at later rounds. The statistics $E_t^L(K_0)$ and $E_t^U(K_0)$ are e-processes constructed as described below.

Fix a grid of reliance levels $\rho_1, \rho_2, \ldots, \rho_S$. The statistics $E_t^L(K_0)$ and $E_t^U(K_0)$ are obtained as a weighted combination of statistics $\{E_{s,t}^L(K_0)\}_{s=1}^S$ and $\{E_{s,t}^U(K_0)\}_{s=1}^S$, with $(E_{s,t}^L(K_0), E_{s,t}^U(K_0))$ obtained by leveraging the tuned PPE estimate \eqref{eq:corrected_observation} with $\rho=\rho_s$, denoted $\hat{K}_{s,t}=\hat{K}_t(\rho_s)$. Let $w_s\geq0$ denote a fixed weight assigned to reliance level $\rho_s$, where the weights satisfy $\sum_{s=1}^{S} w_s = 1$. We define
\begin{equation}
E_t^{L}(K_0)=\sum_{s=1}^{S}
w_s E_{s,t}^{L}(K_0),~\text{and} ~E_t^{U}(K_0)=\sum_{s=1}^{S}w_s E_{s,t}^{U}(K_0).
\label{eq:mixture}
\end{equation}

Following \cite{waudbysmith2024estimating}, the e-processes $E^L_{s,t}(K_0)$ and $E^U_{s,t}(K_0)$ are initialized as $E^L_{s,0}(K_0)=E^U_{s,0}(K_0)=1$ and updated as
\begin{align}
&~E_{s,t}^L(K_0)=E_{s,t-1}^L(K_0)\,e_{s,t}^L(K_0),~\text{and} \notag \\
&~E_{s,t}^U(K_0)=E_{s,t-1}^U(K_0)\,e_{s,t}^U(K_0),
\label{eq:wealth_update}
\end{align}
where
\begin{align}
&~e_{s,t}^L(K_0)=1+\lambda_{s,t}^L\,(\hat{K}_{s,t}-K_0),~\text{and} \notag \\
&~e_{s,t}^U(K_0)=1-\lambda_{s,t}^U\,(\hat{K}_{s,t}-K_0),
\label{eq:betting_factor}
\end{align}
with $\lambda^L_{s,t}$ and $\lambda^U_{s,t}$ being betting stakes, which can be selected based on the history $\mathcal{H}_t$ under the constraints
\begin{equation}
0\le\lambda_{s,t}^L\le\frac{\tau}{\tau+\rho_s},~~~\text{and}~~~0\le\lambda_{s,t}^U\le\frac{\tau}{1+\rho_s\tau}.
\label{eq:stake_bound}
\end{equation}
By the bound \eqref{eq:phi_bound}, these constraints ensure that the betting factors $e^L_{s,t}(K_0)$ and $e^U_{s,t}(K_0)$ remain nonnegative for all $K_0\in[0,1]$. Within these ranges, we set the stakes to a fixed fraction $\eta\in(0,1)$ of the largest admissible values, i.e., $\lambda^L_{s,t}=\eta\tau/(\tau+\rho_s)$ and $\lambda^U_{s,t}=\eta\tau/(1+\rho_s\tau)$, similar to the clipping of the stakes in \cite{waudbysmith2024estimating}.

Since the same nonnegative betting stakes are used for all candidate values, $\bar{E}^L_t(K_0)$ is nonincreasing in $K_0$, whereas $\bar{E}^U_t(K_0)$ is nondecreasing in $K_0$. Hence $\mathcal{C}_t$ forms an interval $\mathcal{C}_t = [L_t, U_t]$.

\begin{algorithm}[t]
\caption{Adaptive Prediction-Powered Evaluation (aPPE)}
\label{alg:appe}
\begin{algorithmic}[1]
\Require Candidate model $f$, sample factors $\{\mathbf{v}_i\}_{i=1}^{N}$, prior parameters $\boldsymbol{\mu}_0$ and $\boldsymbol{\Sigma}_0$ in \eqref{eq:prior_mean} and \eqref{eq:prior_cov}, error probability $\delta$, width threshold $W_{\rm th}$, exploration probability $\tau\in(0,1]$, stake fraction $\eta\in(0,1)$, error split $\epsilon\in(0,1)$, reliance levels $\{\rho_s\}_{s=1}^{S}\subset[0,1]$ with weights $\{w_s\}_{s=1}^{S}$
\State Set the stakes $\lambda^L_{s,t}=\eta\tau/(\tau+\rho_s)$ and $\lambda^U_{s,t}=\eta\tau/(1+\rho_s\tau)$ for all $s$ and $t$
\State Initialize $E^L_{s,0}(K_0)=E^U_{s,0}(K_0)=1$ for all $s$ and all $K_0\in[0,1]$
\For{$t=1,2,\ldots,N$}
  \State Compute $p_{t-1,i}=\sigma(\boldsymbol{\mu}_{t-1}^{\top}\mathbf{v}_i)$ for $i=1,\ldots,N$
  \State Compute the scores $h_{t,i}$ (Appendix~II) and the sampling distribution $\mathbf{q}_t$ via \eqref{eq:sampling}
  \State Draw $I_t\sim\mathbf{q}_t$, and obtain $k_{I_t}$ by applying $f$ to $z_{I_t}$ or by reusing its stored outcome
  \State Compute $\hat{K}_{s,t}=\hat{K}_t(\rho_s)$ via \eqref{eq:corrected_observation} for $s=1,\ldots,S$
  \State Update $E^L_{s,t}(K_0)$ and $E^U_{s,t}(K_0)$ via \eqref{eq:wealth_update} and \eqref{eq:betting_factor}, and combine them via \eqref{eq:mixture}
  \State Compute $L_t$ and $U_t$ via \eqref{eq:cs} over $K_0$
  \State Update $\boldsymbol{\Sigma}_t$ and $\boldsymbol{\mu}_t$ via \eqref{eq:post_cov} and \eqref{eq:post_mean}
  \If{$U_t-L_t\le W_{\rm th}$ \textbf{or} $t=N$}
    \State Set $T=t$ and \textbf{break}
  \EndIf
\EndFor
\State \Return $\mathcal{C}_T=[L_T,U_T]$
\end{algorithmic}
\end{algorithm}

\subsection{Anytime-Valid Coverage}

The confidence sequence \eqref{eq:cs} constructed above covers the target performance $K^*$ simultaneously over all evaluation rounds, and hence also at the data-dependent stopping time \eqref{eq:stopping_time}.

\begin{theorem}[Anytime-Valid Coverage]\label{thm:anytime}
Suppose that, at every round $t$, the sampling distribution $\mathbf{q}_t$ is determined by the history $\mathcal{H}_t$ and takes the form \eqref{eq:sampling}, the betting stakes are determined by $\mathcal{H}_t$ and satisfy \eqref{eq:stake_bound}, and the weights $\{w_s\}_{s=1}^{S}$ are fixed before evaluation. Then the confidence sequence \eqref{eq:cs} satisfies
\begin{equation}
\Pr\left(K^*\in\mathcal{C}_t~\text{for all}~t\ge 1\right)\ge 1-\delta.
\label{eq:anytime_coverage}
\end{equation}
Consequently, the interval $\mathcal{C}_T$ at the stopping time $T$ in \eqref{eq:stopping_time} satisfies the requirement \eqref{eq:anytime_objective}.
\end{theorem}

\begin{proof}
Fix $K_0=K^*$. By \eqref{eq:q_lower}, the conditions of Lemma~1 hold, and, by \eqref{eq:phi_bound} and \eqref{eq:stake_bound}, the betting factors \eqref{eq:betting_factor} are nonnegative. Since Lemma~1 holds for every realization of the previous rounds (see Appendix~III), and the stake $\lambda^L_{s,t}$ is computed from these rounds, averaging the betting factor over the draw of $I_t$ gives $1+\lambda^L_{s,t}(K^*-K^*)=1$, and likewise for $e^U_{s,t}(K^*)$. Hence, by the recursion \eqref{eq:wealth_update}, the wealths $E^L_{s,t}(K^*)$ and $E^U_{s,t}(K^*)$ do not change on average from one round to the next, i.e., they are nonnegative martingales with initial value one. Since the weights are fixed, the same holds for the mixtures $E^L_t(K^*)$ and $E^U_t(K^*)$ in \eqref{eq:mixture}.

Ville's inequality states that a nonnegative supermartingale $M_t$ with $M_0=1$ satisfies $\Pr(\sup_{t\ge0}M_t\ge 1/\alpha)\le\alpha$ for any $\alpha\in(0,1)$. Applying it to the two mixtures, and noting that $\sup_{t\ge0}\bar{E}_t(K^*)=\sup_{t\ge0}E_t(K^*)$ by the definition of the running maximum, gives
\begin{align}
&~\Pr\Big(\sup_{t\ge0}\bar{E}^L_t(K^*)\ge\frac{1}{\epsilon\delta}\Big)\le\epsilon\delta,~\text{and}\notag \\
&~\Pr\Big(\sup_{t\ge0}\bar{E}^U_t(K^*)\ge\frac{1}{(1-\epsilon)\delta}\Big)\le(1-\epsilon)\delta.
\end{align}
By the union bound, with probability at least $1-\delta$, neither threshold in \eqref{eq:cs} is reached at $K^*$ in any round. On this event, since $\bar{E}^L_t(K_0)$ is nonincreasing in $K_0$, every candidate value excluded by the lower threshold is smaller than $K^*$, so that $L_t\le K^*$. Similarly, since $\bar{E}^U_t(K_0)$ is nondecreasing in $K_0$, we have $U_t\ge K^*$. Hence $K^*\in\mathcal{C}_t$ for all $t\ge 1$, which proves \eqref{eq:anytime_coverage}. Since this event holds simultaneously over all rounds, it also holds at the data-dependent stopping time $T$, which establishes \eqref{eq:anytime_objective}.
\end{proof}

The complete adaptive evaluation procedure is summarized in Algorithm~\ref{alg:appe}.

\subsection{Complexity}
\label{subsec:complexity}

aPPE can reduce the number of evaluation rounds as compared to full evaluation, at the cost of the additional per-round complexity of running Algorithm \ref{alg:appe}. First, note that the factor model is fitted offline from the outcomes of the $M$ historical models, without any execution of the model $f$. This fitting is performed once for all candidate models, and thus it does not contribute to per-round complexity.

In terms of per-round complexity, lines~4--6 and~10 in Algorithm \ref{alg:appe}, which are also performed by PPE, require $\mathcal{O}(Nd+d^2)$ operations per round. In fact, they consist of inner products with the $N$ sample factors $\mathbf{v}_i$ and products with the posterior covariance $\boldsymbol{\Sigma}_{t-1}$, whose quadratic forms $\mathbf{v}_i^{\top}\boldsymbol{\Sigma}_{t-1}\mathbf{v}_i$ in the sampling scores are updated via the rank-one update \eqref{eq:post_cov}. Lines~7--9 evaluate the e-processes on a uniform grid of $G$ candidate values $K_0$, which requires $\mathcal{O}(N+SG)$ operations per round. As a result, each round of aPPE requires $\mathcal{O}(Nd+d^2+SG)$ operations, independently of the model $f$. Compared with the $\mathcal{O}(Nd+d^2)$ operations per round of PPE, the additional $\mathcal{O}(SG)$ operations are the computational price to pay for anytime validity, allowing aPPE to stop as soon as the interval width reaches the threshold $W_{\rm th}$, rather than after a fixed number $\bar{T}$ of rounds.

\section{Experiments on Wireless Datasets and Link-Level Simulation}
\label{sec:experiments_rewritten}

In this section, we evaluate the proposed  aPPE on settings that involve fixed datasets for modulation classification \cite{oshea2018},  and sensing-aided millimeter-wave beam prediction \cite{deepsense6g}, as well as link-level simulation for MIMO-OFDM channel estimation \cite{marti2026sionna}. We compare aPPE with the fixed-sample PPE method reviewed in Sec.~III and with uniform sampling. The next section considers evaluations that require the use of a network emulator.

\subsection{Evaluation Setup}
\label{implement}

For each task, we use pretrained task models to fit the factor model offline, as described in Appendix~I. We compare PPE and aPPE by evaluating a fixed test model, which is excluded from offline fitting.

%\footnote{The code and the details of the evaluation setup are available at https://github.com/SpikingJ/aPPE.}
\subsubsection{Modulation Classification}

We use RadioML~2018.01A dataset~\cite{oshea2018}, which contains frames of $1{,}024$ I/Q samples from $24$ modulation classes at $26$ SNR levels from $-20$ to $30$~dB. We construct the fixed benchmark $\mathcal{D}$ by selecting $32$ frames from each modulation--SNR pair, yielding $N=19{,}968$ frames. A prediction is successful when its modulation label is correct, so that $K^*$ is the classification accuracy on $\mathcal{D}$. Offline fitting uses 170 pretrained classifiers from ten architectures: a multilayer perceptron (MLP), a shallow convolutional neural network (CNN), VGG, ResNet, a dilated residual CNN, Inception, a long short-term memory (LSTM) network, a convolutional LSTM deep neural network (CLDNN), a bidirectional gated recurrent unit (GRU) network, and a Transformer. The test model is an Inception classifier~\cite{szegedy2015going} with benchmark accuracy $K^*=0.575$.

\subsubsection{Sensing-Aided Beam Prediction}

We use scenarios~1--9 of DeepSense~6G dataset~\cite{deepsense6g}, comprising $22{,}815$ samples of vehicle-to-infrastructure communication at $60$~GHz. The base station has a camera and a $16$-element phased array, with received-power measurements for a codebook of $64$ beams, and GPS measurements are available at both the base station and the vehicle. Within each scenario, we allocate $50\%$ of the vehicle passes to the fixed benchmark $\mathcal{D}$, yielding $N=11{,}591$ samples. A prediction is successful if its received-power loss relative to the best beam is at most $1$~dB. Offline fitting uses 150 pretrained models, including image-only CNNs, position-only MLPs \cite{morais2023position}, image--position fusion networks \cite{charan2022vision}, and classical classifiers, such as nearest-neighbor methods, random forests, and gradient boosting. The test model is an image-only ResNet-18~\cite{he2016deep} beam predictor with benchmark performance $K^*=0.96$.

\subsubsection{MIMO-OFDM Channel Estimation}
We use the MIMO-OFDM channel estimation benchmark of Sionna Bench~\cite{marti2026sionna}, which evaluates a channel estimator through the link-level simulation of an uplink in which four single-antenna user equipments (UEs) transmit to a base station with $16$ antennas over 3GPP urban microcell channels. Each sample is a slot, i.e., one realization of the channels, the data, and the noise at a given ratio of energy per bit to noise power spectral density $E_b/N_0$. An estimator is successful on a slot if all codewords in the slot are decoded correctly. We construct the benchmark $\mathcal{D}$ from $1{,}840$ slots at each of the values $E_b/N_0 = 2.5, 5, \ldots, 15$~dB, yielding $N = 11{,}040$ samples. Offline fitting uses $42$ channel estimators from eight methods implemented in the benchmark: least-squares (LS) estimation with interpolation~\cite{coleri2002channel}, sparse Bayesian learning~\cite{wipf2004sparse}, linear minimum mean-squared error (LMMSE) estimation, delay-domain truncation~\cite{edfors2000analysis}, Gaussian mixture models~\cite{koller2022asymptotically}, a residual network, fully connected neural networks, and an untrained deep-prior network~\cite{balevi2020massive}. The test model is the hybrid sparse/diffuse estimator~\cite{lyu2026atomic}, with benchmark performance $K^* = 0.782$, and no
variant of this estimator is used in offline fitting.

\subsubsection{Hyperparameters}
The latent dimension and regularization parameter of the factor model are $(d,\kappa)=(16,10)$ for the RadioML 2018.01A dataset, $(32,10)$ for the DeepSense 6G dataset, and $(32, 1)$ for the Sionna Bench. All evaluations use the target error probability $\delta=0.05$. PPE and aPPE follow the adaptive sampling policy in \eqref{eq:sampling}, with the scores and schedule parameters $\beta_0=1$ and $\nu=\gamma=0.25$ in Appendix~II. PPE uses exploration probability $\tau=0.05$, the plug-in variance estimator in \cite{wu2026efficient}, and the fixed evaluation budget $\bar T=4{,}000$. As in~\cite{wu2026efficient}, we also consider uniform sampling, which does not use the predictions: setting $\tau = 1$ in \eqref{eq:sampling} and $p_{t-1,i} = 0$ in \eqref{eq:phi_faq}, the estimate \eqref{est} becomes the sample mean, and the plug-in variance becomes
$\hat{K}(1-\hat{K})$, which yields the classical central limit theorem (CLT) interval, computed at every round $t \leq \bar{T}$ as for PPE. For aPPE, we use $S = 5$ equally weighted reliance levels $\rho_s \in \{0, 0.25, 0.5, 0.75, 1\}$ with exploration probability $\tau = 0.5$, stake fraction $\eta = 0.5$, and error split $\epsilon = 0.5$. To assess the effect of the reliance mixture, we also evaluate aPPE with $S = 1$ and $\rho_1 = 1$, using the same remaining settings. We apply the stopping rule \eqref{eq:stopping_time} with target interval widths $W_{\mathrm{th}} \in \{0.1, 0.05, 0.02\}$, so that, with probability at least $1-\delta$, the midpoint of an interval that reaches these widths deviates from $K^*$ by at most $0.05$, $0.025$, and $0.01$, respectively. All results are averaged over $200$ runs.

\begin{figure*}[t!]
    \centering
    \includegraphics[width=0.66\linewidth]{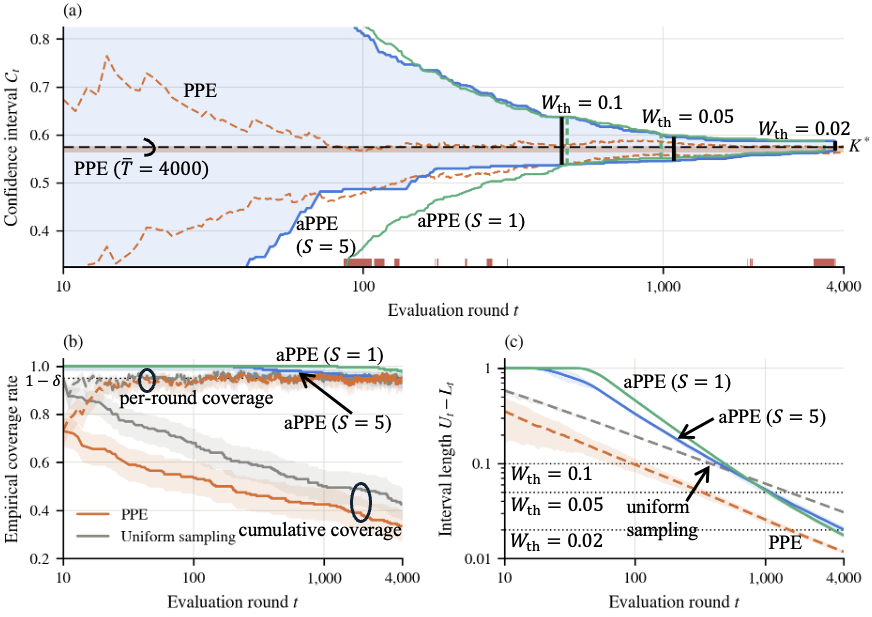}
    \caption{Comparison between the PPE benchmark \cite{wu2026efficient} with a fixed number of rounds $\bar{T}=4{,}000$ and the proposed aPPE with $S=5$ reliance levels, and aPPE with a single reliance level $\rho_1=1$ ($S=1$), for the Inception classifier on RadioML~2018.01A dataset ($K^*=0.575$) and $\delta=0.05$: (a) Intervals $\mathcal{C}_t$ in one evaluation run: the vertical bars mark where aPPE ($S=5$) stops for $W_{\mathrm{th}}=0.1$, $0.05$, and $0.02$, the horizontal orange band is the PPE interval $\mathcal{C}_{\bar{T}}$, and the red blocks at the bottom mark the rounds $t$ at which the PPE interval $\mathcal{C}_t$ does not contain $K^*$; (b) Empirical per-round and cumulative coverage rate of the true performance $K^*$ over 200 runs (the two coincide for aPPE); (c) Average interval length $U_t-L_t$ over 200 runs. Panels (b) and (c) also show uniform sampling.}
    \label{new1}
\end{figure*}

\subsection{Results}

\subsubsection{Modulation Classification}

Fig.~\ref{new1}(a) shows a single evaluation run for the Inception classifier. Confirming the anytime validity of aPPE formalized in Theorem~\ref{thm:anytime}, the aPPE confidence intervals cover the true value $K^*$ at all rounds, including the stopping rounds. In contrast, the intermediate intervals evaluated by PPE at each round exclude $K^*$ at several rounds, as indicated by the red markers. Hence, PPE is overconfident, since its narrow intervals often fail to contain the target performance $K^*$, whereas aPPE trades wider intervals for a guarantee that holds at every round. This causes PPE to stop the evaluation too early, while aPPE can ensure any desired interval width $W_{\rm th}$.

\begin{figure*}[t!]
    \centering
    \includegraphics[width=0.66\linewidth]{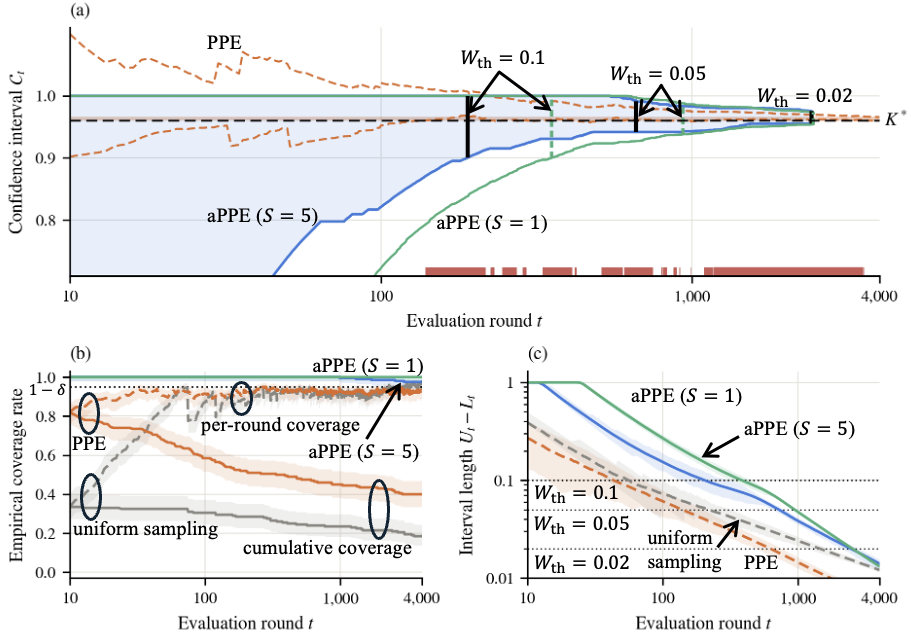}
    \caption{Comparison between PPE with $\bar{T}=4{,}000$, aPPE with $S=5$, and aPPE with $S=1$ for the vision-based ResNet-18 beam predictor on DeepSense 6G dataset ($K^*=0.960$) and $\delta=0.05$: (a) Intervals $\mathcal{C}_t$ in one evaluation run, with the stopping rounds of aPPE ($S=5$) for $W_{\mathrm{th}}=0.1$, $0.05$, and $0.02$, the PPE interval $\mathcal{C}_{\bar{T}}$ (horizontal band), and the rounds $t$ at which the PPE interval $\mathcal{C}_t$ does not contain $K^*$ (red blocks); (b) Per-round and cumulative coverage rate and (c) average interval length over 200 runs, also for uniform sampling.}
    \label{new2}
\end{figure*}

Fig.~\ref{new1}(b) reports the per-round and cumulative coverage rates, and Fig.~\ref{new1}(c) shows the average interval length. The per-round coverage rate at round $t$ is the fraction of runs for which the current interval $\mathcal{C}_t$ contains $K^*$, whereas cumulative coverage is the fraction of runs for which every interval through round $t$ contains $K^*$. For aPPE, the two measures coincide because the running maxima in \eqref{eq:cs} produce nested intervals. PPE's per-round coverage approaches the nominal $95\%$ level over the rounds, but its cumulative coverage continues to decrease, since intermediate intervals may fail to cover $K^*$. In contrast, both aPPE variants maintain cumulative coverage at or above the nominal level $1-\delta$, as guaranteed by Theorem~\ref{thm:anytime}, at the cost of wider intervals than PPE. aPPE with $S=5$ yields narrower intervals than with $S=1$ in the early rounds, and the difference diminishes as more outcomes are collected.

Uniform sampling, which does not use the predictions, behaves like PPE: its per-round coverage is close to the nominal level, but its cumulative coverage falls to $0.43$ at $t = \bar{T}$. Hence, the loss of validity is caused by monitoring CLT intervals over the rounds, rather than by the predictions. Uniform sampling yields wider intervals than PPE at all rounds, and than aPPE with $S = 5$ after about $600$
rounds.

\subsubsection{Sensing-Aided Beam Prediction}
Fig.~\ref{new2} reports results for the ResNet-18 beam predictor ($K^*=0.96$). In the run of Fig.~\ref{new2}(a), although the final PPE interval contains $K^*$, some intermediate PPE intervals exclude it. As shown in Fig.~\ref{new2}(b), PPE's per-round coverage remains below the nominal level, and its cumulative coverage falls substantially below it, whereas both aPPE variants maintain cumulative coverage at or above the nominal level. Hence, the narrow PPE intervals are again overconfident, whereas the wider aPPE intervals remain valid at every round. 

Uniform sampling covers $K^*$ in only a third of the runs at $t = 10$: since $K^* = 0.96$, most runs observe only successes in the first rounds, which yields intervals of zero width. Its cumulative coverage falls to $0.19$ at $t = \bar{T}$. Owing to the small variance $K^*(1-K^*)$ of this predictor, uniform sampling yields narrower intervals than aPPE up to $\bar{T}$ in Fig.~\ref{new2}(c), e.g., $0.012$ instead of $0.014$ at $t = \bar{T}$, but at the cost of this loss of coverage.

\begin{figure*}[t!]
    \centering
    \includegraphics[width=0.66\linewidth]{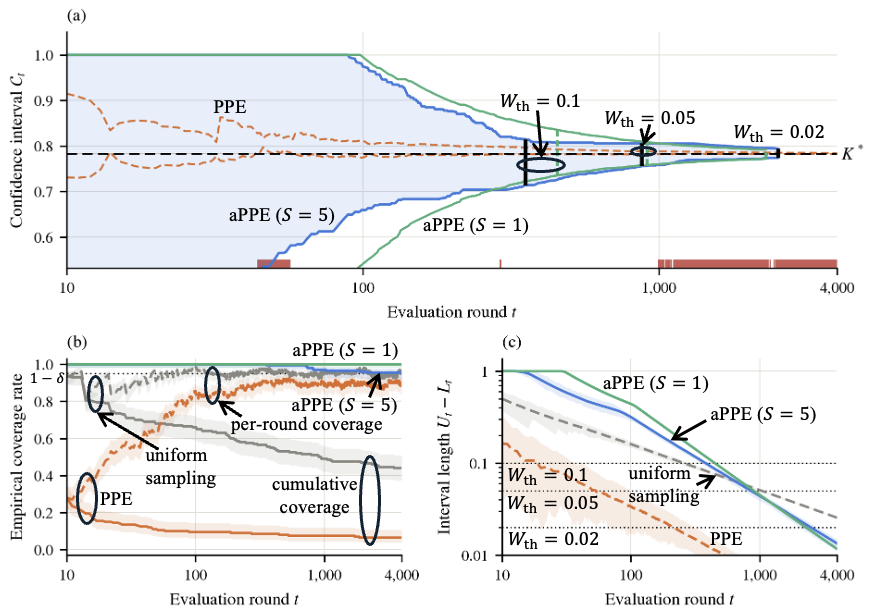}
    \caption{Comparison between PPE with $\bar{T}=4{,}000$, aPPE with $S=5$, and aPPE with $S=1$ for the hybrid sparse/diffuse channel estimator on Sionna Bench ($K^*=0.782$) and $\delta=0.05$: (a) Intervals $\mathcal{C}_t$ in one evaluation run, with the stopping rounds of aPPE ($S=5$) for $W_{\mathrm{th}}=0.1$, $0.05$, and $0.02$, the PPE interval $\mathcal{C}_{\bar{T}}$ (horizontal band), and the rounds $t$ at which the PPE interval $\mathcal{C}_t$ does not contain $K^*$ (red blocks); (b) Per-round and cumulative coverage rate and (c) average interval length over 200 runs, also for uniform sampling.}
    \label{new3}
\end{figure*}

\begin{figure*}[t!]
    \centering
    \includegraphics[width=0.76\linewidth]{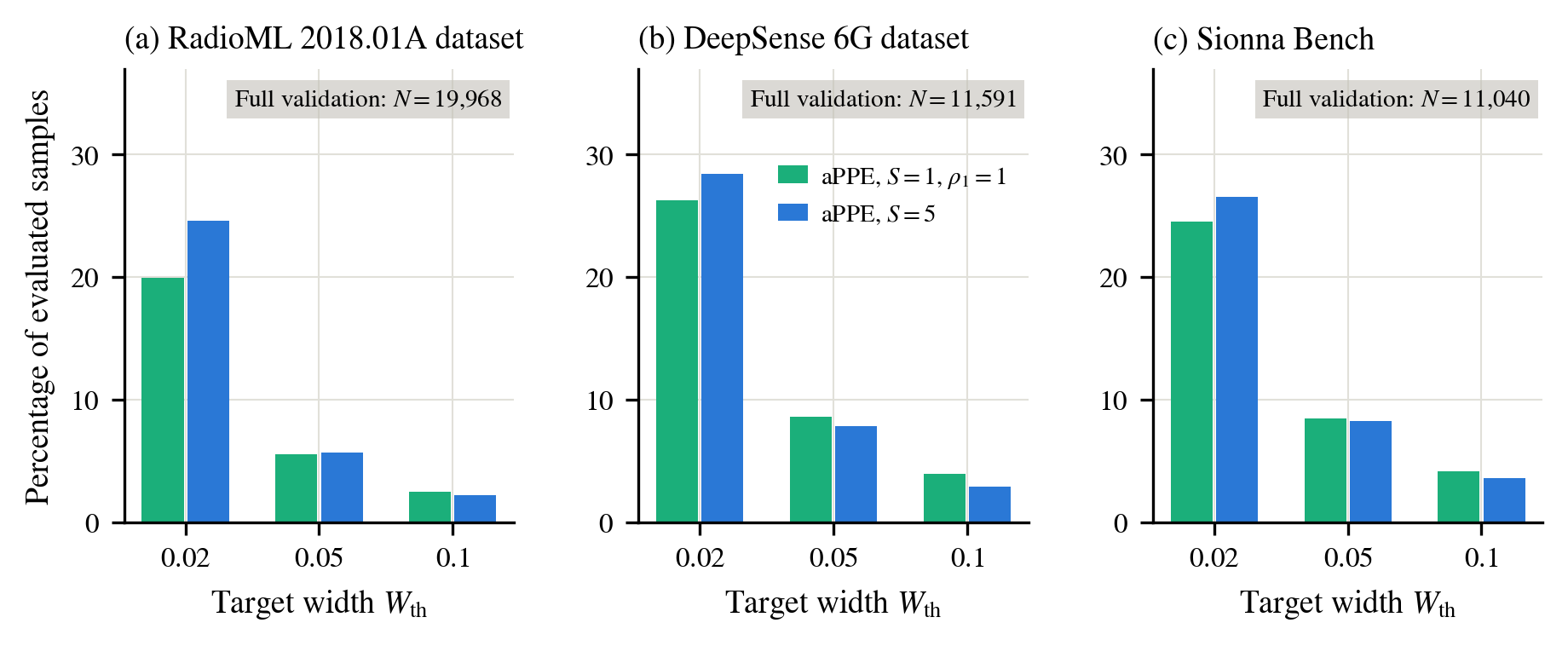}
    \caption{Percentage of the $N$ benchmark samples evaluated by aPPE with a single reliance level $\rho_1 = 1$ ($S = 1$) and with $S = 5$ reliance levels to reach the target interval width $W_{\mathrm{th}}$ with $\delta = 0.05$, averaged over the $12$ test models of each task and $200$ runs per model: (a) RadioML 2018.01A dataset; (b) DeepSense 6G dataset; (c) Sionna Bench. Every distinct sample is counted once, and full validation corresponds to $100\%$.}
    \label{cost}
\end{figure*}

\subsubsection{MIMO-OFDM Channel Estimation}
Fig.~\ref{new3} reports results for the hybrid sparse/diffuse estimator ($K^* = 0.782$). Fig.~\ref{new3}(a) shows a run in which also the final PPE interval $\mathcal{C}_{\bar{T}}$ excludes $K^*$, which
happens in $10.5\%$ of the runs, about twice the target error probability $\delta$. As seen in Fig.~\ref{new3}(b), the per-round coverage of PPE remains around $0.9$ up to $\bar{T}$, and
its cumulative coverage falls below $0.1$. Since the predictions are accurate, the evaluated samples rarely contain prediction errors, and the plug-in variance estimate of PPE is too small, which yields the narrow intervals in Fig.~\ref{new3}(c). These intervals are narrow because PPE is overconfident, not because its estimate is accurate. Uniform sampling, whose variance estimate does not involve the predictions, keeps a per-round coverage close to the nominal level, which supports this explanation, but its cumulative coverage also falls, to $0.44$ at $t = \bar{T}$, and aPPE with $S = 5$ yields narrower intervals than uniform sampling after about $650$ rounds. In contrast, both aPPE variants maintain cumulative coverage at or above the nominal level throughout.

\subsubsection{Evaluation Cost}
Fig.~\ref{cost} summarizes the evaluation cost of aPPE, measured by the percentage of distinct benchmark samples on which the test model is evaluated and averaged over $12$ test models per task, which include the test models of Figs.~\ref{new1}--\ref{new3} and are excluded from offline fitting. For $W_{\mathrm{th}} = 0.1$ and $0.05$, aPPE with $S = 5$ evaluates at most $3.6\%$ and $8.3\%$ of the benchmark, respectively, i.e., it reduces the number of model evaluations by more than $90\%$ as compared to full validation. For $W_{\mathrm{th}} = 0.02$, it evaluates about a quarter of the benchmark. The five-level mixture requires fewer samples than the single reliance level $\rho_1 = 1$ for $W_{\mathrm{th}} = 0.1$ for all test models, whereas for $W_{\mathrm{th}} = 0.02$ full reliance on the predictions requires up to $19\%$ fewer samples.

\section{Experiments on Real-Time RAN Emulation}
\label{sec:emulation}
In this section, we consider the setting in which every evaluation requires running the candidate model inside an emulated cellular network in real time. Specifically, we evaluate an AI-based link-adaptation function on a benchmark of emulated network configurations, where evaluating a single model on the full benchmark takes about $22$ hours.

\begin{figure*}[t!]
    \centering
    \includegraphics[width=0.66\linewidth]{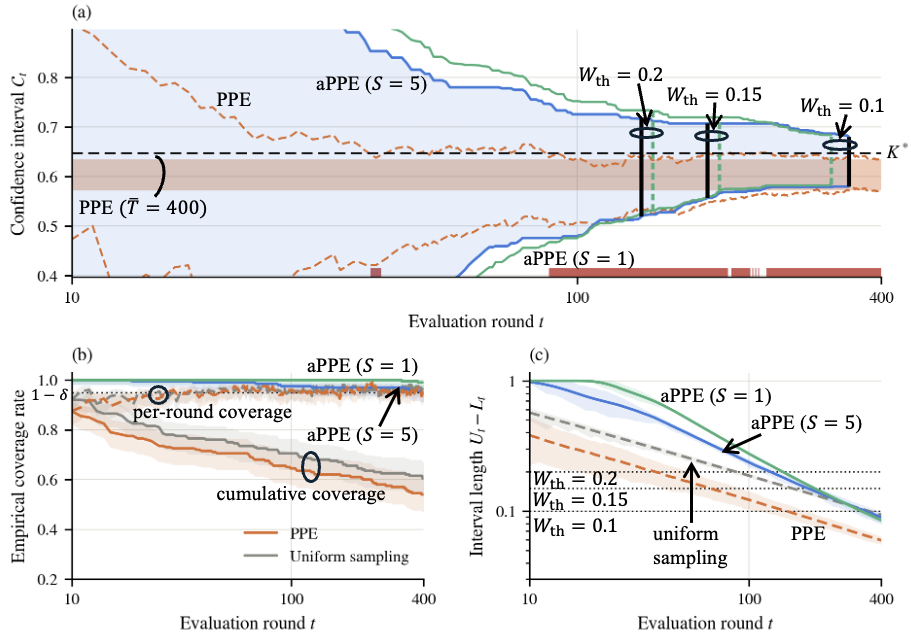}
    \caption{Comparison between PPE with $\bar{T}=400$, aPPE with $S=5$, and aPPE with $S=1$ for the reference predictor of NOSTRAdAMUS on the benchmark of $N = 1{,}200$ emulated network configurations ($K^* = 0.647$) and $\delta = 0.05$: (a) Intervals $\mathcal{C}_t$ in one evaluation run, with the stopping rounds of aPPE with $S=5$ (solid bars) and $S=1$ (dashed bars) for $W_{\mathrm{th}}=0.2$, $0.15$, and $0.1$, the PPE interval $\mathcal{C}_{\bar{T}}$ (horizontal band), and the rounds $t$ at which the PPE interval $\mathcal{C}_t$ does not contain $K^*$ (red blocks); (b) Per-round and cumulative coverage rate and (c) average interval length over 200 runs, also for uniform sampling.}
    \label{new4}
\end{figure*}

\subsection{Experimental Setup}

\subsubsection{AI-Aided Link Adaptation}
Link adaptation selects the modulation and coding scheme (MCS) of every transmission. The outer-loop link
adaptation (OLLA) used in practice corrects the MCS based on hybrid automatic repeat request (HARQ)
feedback, and hence reacts only after decoding errors have occurred. NOSTRAdAMUS~\cite{aghayev2026improving} augments OLLA with a predictor that runs as a dApp at the base station. At the end of each frame, the predictor uses the recent first-transmission block error rates of a UE to estimate the probability $p$ that a new transport block of this UE will require a retransmission in the next frame. The MCS selected by OLLA is then lowered by one if $p \geq 0.9$, raised by one if $p \leq 0.1$, and left unchanged otherwise. The predictors are trained on over-the-air measurements of a UE carried by a user walking indoors in a 5G testbed, and hence need to be validated over a wide range of
channel and load conditions before deployment.

\subsubsection{Benchmark of Emulated Network Configurations}
We construct the benchmark $\mathcal{D}$ using a real-time emulator\footnote{The emulator is available at https://github.com/wineslab/MAC-Gyver.} built on
OpenAirInterface (OAI)~\cite{nikaein2014openairinterface,elkael2026macgyver}. The emulator runs the 5G core network, the base station, and the UEs of OAI in real time, while replacing the physical layer by 3GPP fading-channel
models~\cite{3gpp38901} and by the resulting block error probabilities of the transmissions. Each sample $z_i$ is a network configuration, namely a single cell with saturating downlink traffic, described by four factors: \emph{(i)} the channel model, either one of six single-antenna tapped delay line (TDL) models or a $4 \times 2$ multi-antenna clustered delay line (CDL) model with one of five profiles and three delay spreads; \emph{(ii)} the UE speed, between $0$ and $60$~km/h; \emph{(iii)} the path loss, with a cell mean between $98$ and $113$~dB, i.e., a mean SNR between about $8$ and $23$~dB, and UE-specific offsets of up to $6$~dB; and \emph{(iv)} the number of UEs, equal to $4$, $8$, or $16$. We draw $N =1{,}200$ configurations such that the values of each factor appear approximately equally often. Evaluating a predictor on configuration $z_i$ corresponds to one emulation run with a $10$~s warm-up and a $30$~s measurement period, which takes about one minute.

\subsubsection{Success Criterion}
On configuration $z_i$, the predictor is successful, i.e., $k_i = 1$, if the downlink cell goodput
measured with the predictor is at least $1\%$ larger than the goodput obtained with OLLA alone, averaged over two reference emulation runs that are shared by all predictors. As described in Sec.~II-B, when a configuration is drawn again, its stored outcome is reused. Hence, we measure the cost by the emulation time of the distinct configurations that are evaluated.

\subsubsection{Predictors}
We consider $12$ predictors, all trained on the over-the-air data of~\cite{aghayev2026improving}. The
first one is the predictor released by \cite{aghayev2026improving}, a gradient-boosting model to which we refer as the reference predictor. The other $11$ predictors are trained by us in seven training runs: a gradient-boosting run and an MLP run, which contribute four and two checkpoints, respectively, and five runs that contribute one model each, namely a class-weighted gradient-boosting model, a random forest, a class-weighted logistic regression, a logistic regression with quadratic features, and a Gaussian naive Bayes classifier. Each predictor is evaluated once on all $N$ configurations, which determines its $K^*$ and its row of the outcome matrix $\mathbf{H}$ in Appendix~I. The main test model is the reference predictor, whose benchmark performance is $K^* = 0.647$, and the factor model is fitted on the outcomes of the other $11$ predictors. To verify that the conclusions do not depend on this choice, we also evaluate five other test models, namely the last checkpoints of the gradient-boosting and MLP runs, the random forest, the class-weighted logistic regression, and the naive Bayes classifier. Each test model is excluded from offline fitting together with the other checkpoints of its run.

\subsubsection{Hyperparameters}
The factor-model parameters $d$ and $\kappa$ are
selected as in Sec.~V-A over $d \in \{1, 2, 3, 4, 6\}$ and $\kappa \in \{0.1, 1, 10\}$, since at most $11$ historical models are available. For the reference predictor, this yields $d = 3$ and
$\kappa = 10$. PPE, uniform sampling, and aPPE with $S=5$ and $S=1$ use the settings of Sec.~V-A, except for the fixed budget $\bar{T} = 400$, the target widths $W_{\mathrm{th}} \in \{0.2, 0.15, 0.1\}$, and the stake fraction. These wider target widths are reached within a few hundred rounds. In this regime, the growth of the e-processes \eqref{eq:wealth_update} is limited mainly by the stakes in \eqref{eq:stake_bound} rather than by the variance of the estimates \eqref{eq:corrected_observation}. We hence set the stake fraction to $\eta = 0.9$ instead of $0.5$, a value fixed on synthetic benchmarks before the emulation campaign.

\begin{figure}[t!]
    \centering
    \includegraphics[width=0.8\linewidth]{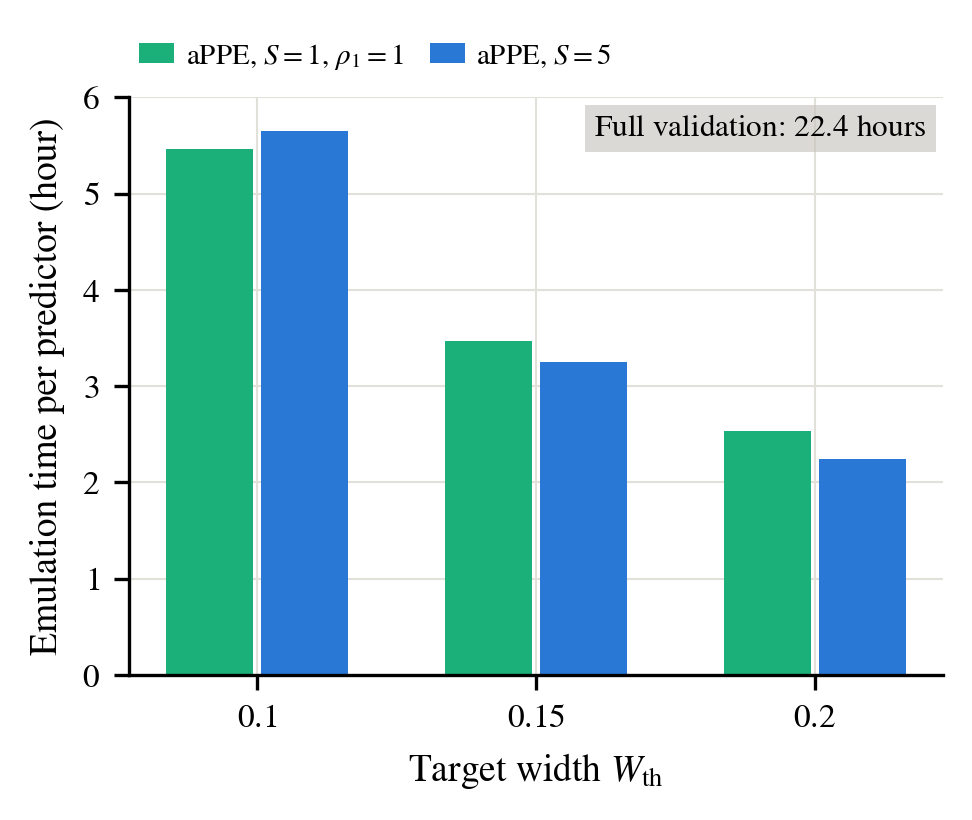}
    \caption{Emulation time needed by aPPE with $S = 1$ and $S = 5$ to reach the target interval width
$W_{\mathrm{th}}$, as compared to $22.4$~hours for full validation, averaged over six test models and $200$ runs per model.}
    \label{new5}
\end{figure}

\subsection{Results}

Fig.~\ref{new4} reports results for the reference predictor ($K^* = 0.647$). Fig.~\ref{new4}(a) shows a run in which the final PPE interval $\mathcal{C}_{\bar{T}}$ does not contain $K^*$, which occurs in $5\%$ of the runs, in line with the target error probability $\delta = 0.05$. In this run, the intermediate PPE intervals exclude $K^*$ at most rounds after $t = 100$, whereas both aPPE variants contain $K^*$ at all rounds and reach the target widths after a few hundred rounds. Hence, PPE is overconfident, whereas aPPE needs more rounds but its intervals remain valid whenever it stops. As shown in Fig.~\ref{new4}(b), the per-round coverage of PPE is close to the nominal level, but its cumulative coverage falls to $0.54$ at $t = \bar{T}$. Uniform sampling behaves in the same way, with cumulative coverage $0.61$ at $t = \bar{T}$, and its intervals are wider than those of aPPE after about $300$ rounds. In contrast, aPPE maintains cumulative coverage at or above the nominal level at all rounds, so that it can be stopped at any round.

Fig.~\ref{new5} shows the emulation time required to reach each target width, averaged over the six test models. With $S = 5$, aPPE reaches $W_{\mathrm{th}} = 0.2$, $0.15$, and $0.1$ after emulating, on average, $10\%$, $15\%$, and $25\%$ of the configurations. This reduces the emulation time per predictor from $22.4$~hours for full validation to $2.2$, $3.3$, and $5.7$~hours, i.e., by $90\%$, $85\%$, and $75\%$, respectively. For all test models and target widths, the interval at the stopping time contains $K^*$ in at least $96\%$ of the runs. The five-level mixture reduces the emulation time of aPPE with $S = 1$ by $12\%$ and $6\%$ for $W_{\mathrm{th}} = 0.2$ and $0.15$, respectively. For $W_{\mathrm{th}} = 0.1$, both variants require between $5.5$ and $5.7$~hours. Once a few hundred outcomes have been observed, the predictions are reliable enough that full reliance on them is nearly optimal, and the mixture, which protects against inaccurate predictions, brings no further reduction.

\section{Conclusion}
\label{sec:conclusion}
This paper has proposed aPPE for evaluating an AI-based wireless function on a costly benchmark for which the outcomes of historical models are available. Experiments on modulation classification, beam prediction, and channel estimation have shown that, unlike fixed-budget PPE, aPPE maintains the nominal coverage when the evaluation is stopped early, and experiments in real-time RAN emulation have shown that aPPE reduces the emulation time by $75\%$ to $90\%$ as compared to full validation. Future work includes the extension to non-binary metrics, the ranking of multiple candidate models, and the use of aPPE on shared hardware-in-the-loop testbeds.

\section*{Appendix I: Training of Factor Models}
Suppose that, before evaluating the candidate model $f_{\mathrm{new}}$, $M$ historical neural models $f_1,\ldots,f_M$ have already been evaluated on all $N$ samples in the test dataset $\mathcal{D}$ using the same task-specific success criterion. For any model $f$, let $k_j(f)\in\{0,1\}$ indicate whether model $f$ succeeds on test sample $j$. The historical outcomes are collected in the matrix $\mathbf{H}\in\{0,1\}^{M\times N}$ with entries $H_{ij}
=
k_j(f_i).$
 The historical outcome matrix $\mathbf{H}$ is first used to learn a shared latent representation of the $M$ historical models and the $N$ test samples. Specifically, we associate each historical model $f_i$ with a model factor $\mathbf{u}_i\in\mathbb{R}^d$ and each test sample $j$ with a sample factor $\mathbf{v}_j\in\mathbb{R}^d$, where $d$ denotes the latent dimension. Using a logistic factor model, the success probability of historical model $f_i$ on test sample $j$ is modeled as $p_{ij}
=
g\!\left(
\mathbf{u}_i^{\mathsf T}\mathbf{v}_j
\right),$ 
where $g(x)$ is the sigmoid function defined as $g(x)=1/(1+\exp(-x))$.

To learn the latent factors from the historical outcomes $\mathbf{H}$, we define the Bernoulli log-likelihood as $\ell(h,p)=h\log p+(1-h)\log(1-p)$. For a regularization parameter $\kappa>0$, the historical model factors $\{\widehat{\mathbf{u}}_i\}_{i=1}^{M}$ and sample factors $\{\widehat{\mathbf{v}}_j\}_{j=1}^{N}$ are jointly estimated as
\begin{equation}
\begin{split}
\left(
\{\widehat{\mathbf{u}}_i\}_{i=1}^{M},
\{\widehat{\mathbf{v}}_j\}_{j=1}^{N}
\right)= &~
\arg\max_{\{\mathbf{u}_i\},\{\mathbf{v}_j\}}
\Bigg\{
\sum_{i=1}^{M}
\sum_{j=1}^{N}
\ell
\left(
H_{ij},
g(\mathbf{u}_i^{\mathsf T}\mathbf{v}_j)
\right) \notag \\
&~
-
\frac{\kappa}{2}
\left(
\sum_{i=1}^{M}\|\mathbf{u}_i\|_2^2
+
\sum_{j=1}^{N}\|\mathbf{v}_j\|_2^2
\right)
\Bigg\},
\end{split}
\label{eq:historical_factor_fit}
\end{equation}
where the first term fits the observed historical outcomes, while the regularization controls the magnitudes of the latent factors. Once estimated, the sample factors $\{\widehat{\mathbf{v}}_j\}_{j=1}^{N}$ remain fixed during the evaluation of the candidate model.

\section*{Appendix II: Calculation of Score $h_{t,i}$}
Motivated by the oracle variance-minimizing policy derived in \cite{wu2026efficient}, we define the variance-reduction score for test sample $i$ as
\begin{equation}
s_{t,i}^{\mathrm{o}}
=
\sqrt{
p_{t-1,i}
\left(
1-p_{t-1,i}
\right)
},
\qquad
i=1,\ldots,N.
\label{eq:oracle_sampling_score}
\end{equation}
A larger score is assigned to a sample whose predicted outcome is more uncertain and hence contributes more strongly to the variance of the performance estimate.

The second component aims to improve the candidate-factor estimate, which is particularly useful when only a small number of candidate outcomes have been observed. Using the current posterior mean and
covariance of the candidate factor, we define $w_{t-1,j}=
p_{t-1,j}
\left(
1-p_{t-1,j}
\right)$
and
$\mathbf{r}_{t-1}
=
\frac{1}{N}
\sum_{i=1}^{N}
w_{t-1,i}
\mathbf{v}_i$.
Following the posterior-variance reduction criterion in~\cite{wu2026efficient}, the active-learning score is given by
\begin{equation}
s_{t,i}^{\mathrm{a}}
=
\frac{
w_{t-1,i}
\left(
\mathbf{v}_i^{\mathsf T}
\boldsymbol{\Sigma}_{t-1}
\mathbf{r}_{t-1}
\right)^2
}{
1+
w_{t-1,i}
\mathbf{v}_i^{\mathsf T}
\boldsymbol{\Sigma}_{t-1}
\mathbf{v}_i
}.
\label{eq:active_sampling_score}
\end{equation}
This score approximates the reduction in the posterior variance of the predicted average performance that would result from evaluating sample $i$. Hence, a larger $s_{t,i}^{\mathrm{a}}$ indicates a more informative sample for refining the candidate factor.

To combine the two sampling objectives, we normalize the two scores as $h_{t,j}^{\mathrm{o}}
=s_{t,j}^{\mathrm{o}}/
\sum_{k=1}^{N}s_{t,k}^{\mathrm{o}}$ and 
$h_{t,j}^{\mathrm{a}}
=s_{t,j}^{\mathrm{a}}/
\sum_{k=1}^{N}s_{t,k}^{\mathrm{a}}$. Following \cite{wu2026efficient}, more emphasis is placed on active learning during the early evaluation rounds, while variance reduction becomes increasingly important as the candidate factor is refined. The mixing weight is then defined as
\begin{equation}
\alpha_t
=
\max
\left\{
0,
1-\frac{t}{\nu \bar{T}}
\right\}
\label{eq:active_mixing_weight}
\end{equation}
and the tempering exponent as
\begin{equation}
\beta_t
=
\beta_0
\min
\left\{
1,
\frac{t}{\gamma \bar{T}}
\right\},
\label{eq:tempering_exponent}
\end{equation}
where for aPPE, $\bar{T}$ is replaced by the maximum number of rounds $N$, $\nu>0$ and $\gamma>0$ control the transition schedules, and $\beta_0>0$ controls the tempering strength. The two normalized scores are then combined as
\begin{equation}
h_{t,i}
=
\left(
(1-\alpha_t)h_{t,i}^{\mathrm{o}}
+
\alpha_t h_{t,i}^{\mathrm{a}}
\right)^{\beta_t}.
\label{eq:combined_sampling_score}
\end{equation}

\section*{Appendix III: Proof of Lemma 1}
In round $t$, the prediction vector $p_{t-1}$ and the sampling distribution $q_t$ are determined before the index $I_t$ is drawn. Averaging over the draw of $I_t$ alone therefore gives
\begin{align}
&\frac{\rho}{N}\sum_{j=1}^{N}
p_{t-1,j}
+ \sum_{j=1}^{N} q_{t,j}
\frac{k_j - \rho p_{t-1,j}}
{N q_{t,j}} \nonumber\\
&= \frac{\rho}{N}\sum_{j=1}^{N}
p_{t-1,j}
+ \frac{1}{N}\sum_{j=1}^{N}
\left(k_j - \rho
p_{t-1,j}\right) \nonumber\\
&= \frac{1}{N}\sum_{j=1}^{N} k_j = K^*.
\end{align}

\bibliographystyle{IEEEtran}
\bibliography{refs}

\end{document}